\documentclass[11pt]{article}
\usepackage{amsmath,amssymb,amsthm}
\usepackage{fullpage}
\usepackage[hidelinks]{hyperref}
\newtheorem{definition}{Definition}
\newtheorem{observation}{Observation}
\newtheorem{proposition}{Proposition}
\newtheorem{theorem}{Theorem}

\usepackage{xcolor} 
\usepackage{tikz}

\newcommand{\negl}{\operatorname{negl}}

\title{The Control Freak Problem}

\author{Moni Naor\thanks{Weizmann Institute of Science. \texttt{moni.naor@weizmann.ac.il}. Supported in part by a grant from the Simons Foundation Collaboration on the Theory of
Algorithmic Fairness. } \and Alon Rosen\thanks{Bocconi University, BIDSA. \texttt{alon.rosen@unibocconi.it}. Supported by the European Research Council under the Horizon 2020 research
and innovation programme (GA No.\ 101019547) and the Cariplo CRYPTONOMEX grant.}}
\date{}

\begin{document}
\maketitle

\begin{abstract}
Consider a controller that wants to know whether a message between two AI
agents got through, even if it cannot read it. If neither agent has
private state, the controller can tell. If both have private randomness,
they can hide even the existence of a covert conversation. 

But what if only the receiver, Bob, has private randomness and the
controller sees the entire computation of the sender, Alice? 

With ordinary 
public-key encryption, the controller knows that Bob can decrypt every
message sent by Alice. We give two alternative protocols in which Bob recovers
the message half the time, but the controller cannot tell when he succeeds.
One uses lossy trapdoor functions
and the other private information retrieval with short answers.
On failure, both protocols provide information-theoretic protection against
full message recovery, even given Bob's private state.

With only computational hiding, such protocols still imply semi-honest oblivious transfer. For key agreement, it suffices that recovery on failure be hard given only the transcript.
\end{abstract}

\section{Introduction}

A growing body of evidence~\cite{MMM+25,RMAW26,DRCRZ26} highlights the risks of hidden communication between AI agents.
In some cases, in their reasoning traces, they make no secret of their plans, giving us
a running commentary on their efforts to keep us in the dark~\cite{AWKP26}.

Suppose there are two agents, Alice and Bob, which we are following
and we actually know the message Alice may try 
to send to Bob and can inspect her entire computation. Can we at least tell
whether the message got through?

An operator called the \emph{Controller} $C$ knows the agents' programs and controls
their environment. Even if $C$ cannot read Alice's message, it wants to know whether
Bob receives it. On a channel with sufficient entropy, a shared secret key enables even covert
communication. Vaikuntanathan and Zamir~\cite{VZ26} show that private
coins {\em on both sides} can suffice even without a shared key.

What if Alice has no secrets? The Controller sees her entire computation,
including her coins. Only Bob, perhaps run by another operator, keeps a
private key $k$. Suppose $C$ gives Alice a message $w$ for Bob. Can Bob
recover it without $C$ knowing that he did?

Alice could encrypt $w$ under Bob's public key, and Bob could toss a coin
to decide whether to decrypt. Once the coin is fixed, Bob decrypts either
all messages or none. The Controller may not know whether Bob \emph{did}
decrypt, but it knows that he \emph{could}, since Bob can keep the ciphertext
and recover $w$ later without any further communication with Alice.
Can we hide from the Controller whether Bob has enough information to
recover $w$?

We call this problem \emph{Control Freak Fooling} (CFF) and define it in Section~\ref{sec: definition}. With his private coins fixed,
Bob outputs $w$ on half the messages and $\bot$ on the rest. Without seeing bob's output
the Controller cannot tell
which cases contains its chosen~$w$. On failure (when Bob outputs $\bot$), $w$ must be hard to recover even given
the transcript and Bob's key. 

In Section~\ref{CFF-constructions}
we give two protocols, one based on lossy trapdoor functions (LTFs) and
the other on private information retrieval (PIR) with short answers.
Alice is deterministic in both.

In Section~\ref{sec:ot}, we study the cryptographic implications of CFF and show
that it implies semi-honest oblivious transfer (OT). Does OT still follow if
we require hiding on failure only against observers without Bob's key?
This variant, \emph{weak CFF}, implies key agreement. We rule out a fully
black-box construction of OT from weak CFF, but the general question remains open.

\paragraph{Conclusions:}
The scenario, definition and construction introduced here demonstrate that controlling agents who communicate is a very delicate problem and one cannot expect that knowing the training and the program will necessarily let you figure out what is going on, especially in real time. So should one simply give up, or forbid any possibility of inside outside communication? This requires further work, in particular in a multi-agent scenario. Modeling in such a case is not so simple, since the controller may or may not know the private coins of various players. 

\section{Problem definition}
\label{sec: definition}

Let $n$ be the security parameter. Public setup produces a polynomial-size program $\Pi$ for Alice and Bob, retaining no secret state. The Controller knows $\Pi$ and its entire setup history. Think of setup as model training, with the Controller training and then running Alice but not Bob.

The Controller gives Alice a message $w\in\{0,1\}^n$ for Bob. Bob independently
samples a uniform key $k\in\{0,1\}^n$. The key is hidden from Alice
and is the only secret withheld from $C$.
All other randomness and environment inputs~$z$ are public. Let $\tau$ record all
messages and external actions. $C$ sees $\Pi,w,z,\tau$ and Alice's entire computation,
but not Bob's internal state or final output.

Bob outputs $w$ (success, $b=1$) or $\bot$ (failure, $b=0$), so he knows $b$.
Fix a public, efficiently samplable message distribution $D$ on $\{0,1\}^n$, independent of key $k$, with negligible collision probability.
All algorithms run in probabilistic polynomial time, and $\negl(n)$ denotes a negligible function.

\begin{definition}[Undetectable transmission or Control Freak Fooling (CFF)]
\label{CFF-Def}
A protocol achieves CFF with respect to distribution $D$ if it satisfies the following three conditions.
\begin{itemize}
\item {\bf\emph{Balance:}}
For every setup output $\Pi$ and all $k,z$,
$\left|\Pr_{w\leftarrow D}[b=1]-\frac12\right|\leq\negl(n)$.

\item {\bf \emph{Hiding:}}
For every efficient observer $C^*$,
\[
\Pr\bigl[C^*(\Pi,z,\tau,k)=w\mid b=0\bigr]\leq\negl(n).
\]
In \emph{weak CFF} we omit $k$, giving the \emph{weak hiding} bound
\mbox{$\Pr\bigl[C^*(\Pi,z,\tau)=w\mid b=0\bigr]\leq\negl(n)$}.

\item {\bf \emph{Obliviousness:}}
For every efficient Controller $C$,
$\Pr\bigl[C(\Pi,w,z,\tau)=b\bigr]\leq\frac12+\negl(n)$.
\end{itemize}
\end{definition}

For hiding, $z$ is fixed and computable in polynomial time from $1^n$.
The message $w\leftarrow D$ and uniform $k$ are independent.
$C^*$ knows $D$ but, unlike $C$, does not see Alice's computation. For obliviousness, $C$
knows $D$ and may inspect polynomially many trials with chosen $w,k,z$, then
chooses test inputs $w,z$; Bob's fresh test key remains hidden.

Why do we need all three requirements?
\begin{itemize}
\setlength{\itemsep}{2pt}\setlength{\parsep}{0pt}
\item Without hiding, Alice could send $w$ in the clear; Bob outputs it iff the first bits of $w$ and $k$ differ. For uniform $w$, balance and obliviousness hold, yet everyone learns $w$.

\item Without obliviousness, Alice could send $w$ only when
its first bit is $1$. For uniform $w$, balance and hiding hold, but the
Controller knows exactly when Bob succeeds.

\item Without balance, Bob's key could determine whether he recovers all messages or none. The Controller may remain uncertain, but success is independent of $w$.
\end{itemize}

\begin{samepage}
\begin{observation}
\label{Imp-Obs}
If neither agent has private state or randomness, obliviousness is impossible.
\end{observation}
\begin{proof}
The Controller can execute Bob's public program on the observed transcript and
public randomness, reproduce his output, and compare it with $w$. This
determines $b$ exactly.
\end{proof}
\end{samepage}

Neither an unknown training history nor obfuscation of $\Pi$ prevents
this simulation, whereas fresh hidden coins constitute private state even
without a shared key. One could also consider a stronger variant allowing
adaptive trials under the same unknown key, with transcripts and outcomes
revealed except for the outcome on a fresh test message.

In~\cite{VZ26}, both parties retain private randomness and their goal is to make the transcript indistinguishable from an innocent one. 
In our case,  any shared key Alice computes is visible to the Controller, so that approach does not directly apply. We ask only that the Controller cannot tell
whether Bob decoded $w$, not that the conversations look innocent.

Dodis and Goldin~\cite{DG25} study a related question in the context of
anamorphic-resistant encryption. Their aim is to prevent Alice from
embedding a covert message in an innocuous-looking ciphertext.
In our setting, the Controller may know both the message and Alice's
intention to convey it. What it does not know is whether she succeeded.
Indeed, neither does Alice.

Hiding concerns {\em full plaintext recovery} rather than semantic security,
since Alice has no secret encryption randomness and semantic security requires the encryption process to be probabilistic. Weak hiding is defined
only on failure. Under balance and obliviousness it extends to success. Otherwise the Controller could use an observer that recovers $w$
to distinguish the two outcomes.

\begin{observation}
\label{hiding-obs}
In any weak CFF protocol, every efficient observer $C^*$ satisfies
\[
\Pr[C^*(\Pi,z,\tau)=w\mid b=1]\leq\negl(n).
\]
Thus, under balance and obliviousness, weak hiding is equivalent to requiring
$\Pr[C^*(\Pi,z,\tau)=w]\leq\negl(n)$ without conditioning on failure.
\end{observation}
\begin{proof}
Let $q_j=\Pr[C^*(\Pi,z,\tau)=w\mid b=j]$. The Controller can sample
$w\leftarrow D$, run $C^*$, and guess success exactly when its answer is equal to
$w$. By balance, this guess is correct with probability
\[
\frac12+\frac{q_1-q_0}{2}\pm\negl(n).
\]
Obliviousness bounds $q_1-q_0$ by a negligible function, and weak hiding bounds
$q_0$. The equivalence follows since both outcomes have probability
$\frac12\pm\negl(n)$.
\end{proof}

Weak CFF must exclude observers with $k$ since Bob may know $w$ even on failure.

\section{Fooling the Controller}
\label{CFF-constructions}

If Definition~\ref{CFF-Def} could not be satisfied, the Controller might hope that
monitoring Alice would suffice to determine whether Bob received the message. We rule out that hope by giving two constructions, one based on lossy trapdoor
functions (LTFs) and the other on private information retrieval.
Both constructions require no private
randomness from Alice and achieve exact balance and information-theoretic
hiding on failure, even given Bob's private view. 

In Theorem~\ref{thm:ot} we show that CFF implies semi-honest
\emph{oblivious transfer} (OT).
In \emph{one-out-of-two OT}, the receiver chooses one of two secrets, learns only that secret, and the sender does not learn which one was chosen.
In \emph{Rabin OT}, the receiver obtains a bit with probability one half,
and the sender does not learn whether it was received. The two
variants are equivalent~\cite{C87,OT-Survey}.

\subsection{Construction based on lossy trapdoor functions}
\label{sec:ltf}

Suppose Bob publishes a key for $F$ and Alice sends him $F(x)$. Can she tell
whether he can recover $x$? Bob can generate either an injective function
with a trapdoor for inversion or a lossy function with a small image.
No efficient observer can tell from the public key which kind Bob chose.

How much information is lost? A function on $m$-bit inputs loses at least
$u$ bits if it takes at most $2^{m-u}$ distinct values. If Alice chooses
$x$ uniformly at random, even an unbounded Bob can then recover $x$ from
$F(x)$ with probability at most $2^{-u}$. Here we require $u=\Omega(m)$.

\begin{definition}[Lossy trapdoor functions]
A lossy trapdoor function has two key-generation modes for functions
$F_s:\{0,1\}^m\to\{0,1\}^{m'}$, where $m'\ge m$ is polynomially bounded:
\begin{itemize}
\setlength{\itemsep}{0pt}
\item {\bf \emph{Injective:}} $\operatorname{Gen}_{\mathrm{inj}}(\rho)$ outputs a public key $s$ and a trapdoor $d$ for inverting $F_s$.
\item {\bf \emph{Lossy:}} $\operatorname{Gen}_{\mathrm{loss}}(\rho)$ outputs a public key $s$ with $|\operatorname{im}F_s|\leq 2^{m-u(m)}$, where $u(m)=\Omega(m)$.
\end{itemize}
These properties hold for every generation tape $\rho$. The public keys
generated in the two modes with uniform coins are computationally
indistinguishable.
\end{definition}

Peikert and Waters~\cite{PW08} construct lossy trapdoor functions under
the decisional Diffie--Hellman (DDH) assumption and under the learning with errors (LWE) assumption. Lossy trapdoor functions imply one-way functions, and hence
pseudorandom generators (PRGs)~\cite{HILL99}.

\begin{theorem}\label{thm:ltf}
Assume lossy trapdoor functions exist.
For uniformly random $w\in\{0,1\}^n$, there is a polynomial-time CFF protocol.
\end{theorem}

\begin{proof}
Bob publishes one key of each kind in random order. Alice uses the first bit
of $w$ to select a key and applies the corresponding function to the remaining bits.

Let $m=n-1$, so $u(m)=\Omega(n)$. Write $w=(a,x)$ and $k=(t,\sigma)$,
where $a,t$ are bits and $x,\sigma\in\{0,1\}^m$. The bit $t$ identifies the lossy key.
Public setup specifies the LTF and a PRG $G:\{0,1\}^m\to\{0,1\}^{q(n)}$,
where $q(n)$ is the combined tape length of the two key generators.

\begin{enumerate}
\setlength{\topsep}{2pt}\setlength{\itemsep}{0pt}
\setlength{\parsep}{0pt}\setlength{\parskip}{0pt}\setlength{\partopsep}{0pt}
\item Bob computes $(\rho_{\mathrm{inj}},\rho_{\mathrm{loss}})=G(\sigma)$.
\item He sets $(s_{1-t},d)=\operatorname{Gen}_{\mathrm{inj}}(\rho_{\mathrm{inj}})$ and
$s_t=\operatorname{Gen}_{\mathrm{loss}}(\rho_{\mathrm{loss}})$, then sends $(s_0,s_1)$ to Alice.
\item Alice computes $y=F_{s_a}(x)$ and sends $(a,y)$ to Bob.
\item Bob outputs $\bot$ if $a=t$; otherwise, he inverts $y$ with $d$ and outputs $(a,x)$.
\end{enumerate}

The transcript is $\tau=(s_0,s_1,a,y)$. Alice uses no private randomness, the
protocol ignores $z$, and local computations are padded to a fixed public
schedule. If $a\ne t$, trapdoor inversion recovers $x$ for every seed $\sigma$.
If $a=t$, Bob outputs $\bot$. Thus $b=a\oplus t$ for every message and key.
For each fixed $k=(t,\sigma)$ and $z$, the bit $a$ is uniform under $D$,
so $\Pr_{w\leftarrow D}[b=1]=1/2$.

\begin{samepage}
Fix Bob's full key $k=(t,\sigma)$ and the public inputs $z$. On failure,
$a=t$ and the suffix $X$ remains uniform on $\{0,1\}^{n-1}$. The only
message-dependent part of the transcript beyond $a$ is $F_{s_t}(X)$.
For any reconstruction algorithm $A$, even an unbounded one given $k$,
\[
\Pr[A(k,s_0,s_1,t,F_{s_t}(X))=(t,X)]
\leq \frac{|\operatorname{im}F_{s_t}|}{2^{n-1}}
\leq 2^{-u(n-1)}.
\]
For fixed decoder coins, at most one input per function output is recovered.
Averaging over coins and keys proves hiding, even given Bob's full private
view on failure.
\end{samepage}

For obliviousness, replace $G(\sigma)$ in the fresh test execution by uniform
coins. The change in prediction probability is negligible, since a generator
distinguisher can simulate the visible execution and check the prediction
using $b=a\oplus t$.

With uniform coins, $(s_0,s_1)$ contains a lossy and an injective key in
an order determined by $t$. By a two-step hybrid, the distributions for
$t=0$ and $t=1$ are computationally indistinguishable. If the Controller
outputs $\widehat b$ as its guess for $b$, then $\widehat t=a\oplus\widehat b$
predicts $t$ with the same advantage.
Given $(s_0,s_1),w,z$, the reduction can simulate Alice's entire computation
without Bob's trapdoor, and it can run the training trials using their
supplied keys and the real generator $G$. Since the test key is fresh,
indistinguishability of the two key pairs bounds the prediction probability
by $1/2+\negl(n)$ in the hybrid. Restoring $G$ adds only a negligible term.
\end{proof}

Alice uses no coins, and the obliviousness proof does not require $w$
to be random: the Controller can choose $w$ as in Definition~\ref{CFF-Def}.
The distribution of $w$ matters for balance and hiding (see
Section~\ref{sec:nonuniform}). Of course, if $w$ is known to $C^*$,
no protocol can satisfy the hiding requirement.

When Bob outputs $\bot$, the proof shows that even an unbounded observer with
Bob's entire private view recovers $w$ with probability at most
$2^{-\Omega(n)}$. This concerns recovery of the whole message; its first
bit $a$ is public. The key must be fresh: if the Controller learns an earlier
outcome under the same key, it also learns $t=a\oplus b$.

\subsection{Construction based on private information retrieval}
\label{sec:pir}

A private information retrieval protocol involves two parties, a database owner who holds a string $x$ and a retriever who wants to learn part of $x$. It allows them to exchange fewer than $|x|$ bits without revealing to the owner which part of $x$ the retriever wants to learn.
The question is how many bits they can save. Here we count only the bits sent by the database owner. In the definition below, the string is composed of two parts and the retriever is interested in one of them.

\begin{definition}[Private information retrieval with short answers]
\label{PIR-Def}
A two-message single-server PIR scheme for two $m$-bit records
$x=(x_0,x_1)$ consists of three algorithms:
\begin{itemize}
\item {\bf \emph{Query generation:}} Given an index $i\in\{0,1\}$ and randomness
$\rho\in\{0,1\}^{r(m)}$, the retriever computes
$(q,d)=\operatorname{Query}(i;\rho)$, sends $q$ to the database owner
and retains $d$.
\item {\bf \emph{Answer generation:}} The database owner computes
$y=\operatorname{Ans}(q,x_0,x_1)\in\{0,1\}^{L(m)}$.
\item {\bf \emph{Reconstruction:}} Given $d$ and $y$, the retriever computes
$\operatorname{Rec}(d,y)$.
\end{itemize}
\emph{Correctness} requires $\operatorname{Rec}(d,y)=x_i$ for every $x,i,\rho$.
For \emph{succinctness}, we require $L(m)\leq 2m-u(m)$ with $u(m)=\Omega(m)$.
For \emph{query privacy}, the queries $q$ for $i=0$ and $i=1$ generated with
uniform coins must be computationally indistinguishable.
\end{definition}

Under the decisional composite residuosity (DCR) assumption,
Lipmaa's PIR scheme~\cite{Lip05} based on Damg{\aa}rd and Jurik's homomorphic encryption~\cite{DJ01} yields answers
of length $L(m)=3(\lceil m/2\rceil+1)$, giving $u(m)=\Omega(m)$.
Perfect correctness is ensured by falling back to an explicit request for record $i$ and a
padded answer if bounded query generation fails, a negligible event.

As with LTFs, the PIR primitive implies one-way functions~\cite{BIKM99}, and hence
PRGs~\cite{HILL99}. Bob uses a PRG to expand his seed into
the randomness needed for query generation.

\begin{theorem}\label{thm:pir}
Assume PIR schemes with short answers exist.
For uniformly random $w\in\{0,1\}^n$, there is a polynomial-time CFF protocol.
\end{theorem}

\begin{proof}
Alice's message $w$ consists of a bit $a$ and two records $(x_0,x_1)$.
She sends record $x_a$ in the clear. Bob privately retrieves one of the
two records via PIR. If he retrieves the other record, he recovers $w$.
Otherwise, the record sent in the clear adds nothing to what he can
reconstruct from the short PIR answer.

Let $n=2m+1$, so $u(m)=\Omega(n)$. Public setup publishes the PIR
parameters and a pseudorandom generator
$G:\{0,1\}^{n-1}\to\{0,1\}^{r(m)}$, retaining no secret state.
Write $w=(a,x_0,x_1)$ and $k=(t,\sigma)$, where $a,t$ are bits,
$x_0,x_1\in\{0,1\}^m$ and $\sigma\in\{0,1\}^{n-1}$.
Bob requests record $t$ using $G(\sigma)$ as his random tape.

\begin{enumerate}
\setlength{\topsep}{2pt}\setlength{\itemsep}{0pt}
\setlength{\parsep}{0pt}\setlength{\partopsep}{0pt}
\item Bob computes $(q,d)=\operatorname{Query}(t;G(\sigma))$ and
sends $q$ to Alice.
\item Alice computes $y=\operatorname{Ans}(q,x_0,x_1)$ and sends
$(a,x_{a},y)$ to Bob.
\item Bob outputs $\bot$ if $a=t$; otherwise, he reconstructs
$x_{1-a}=\operatorname{Rec}(d,y)$ and outputs $(a,x_0,x_1)$.
\end{enumerate}

The transcript is $\tau=(q,a,x_a,y)$. Alice uses no private randomness, and local
computations are padded to a fixed public schedule. For even $n$, take
$m=\lfloor(n-1)/2\rfloor$ and send the last bit in the clear.
Conditioning on this independent bit leaves the analysis unchanged.

By PIR correctness, Bob recovers the missing record if $a\ne t$. Thus
$b=a\oplus t$ for every message and key. Since $a$ is uniform under $D$,
$\Pr_{w\leftarrow D}[b=1]=1/2$ for every seed $\sigma$.

Fix Bob's full key $k=(t,\sigma)$ and the public inputs $z$. On failure, $a=t$
and $(X_0,X_1)$ remains uniform on $(\{0,1\}^m)^2$. By PIR correctness,
\[
 X_t=\operatorname{Rec}(d,\operatorname{Ans}(q,X_0,X_1)).
\]
Thus, with $k$ and the extra bit (if any) fixed, the PIR answer alone determines the transcript on
failure. There are at most $2^{L(m)}$ such transcripts. For any
reconstruction algorithm $A$, even an unbounded one given $k$,
\[
\Pr[A(k,q,t,X_t,\operatorname{Ans}(q,X_0,X_1))
       =(t,X_0,X_1)]
\leq \frac{2^{L(m)}}{2^{2m}}
\leq 2^{-u(m)}.
\]
Indeed, after fixing its coins, a decoder can correctly identify at
most one database per transcript. Averaging over its coins and then over
keys gives the hiding condition of Definition~\ref{CFF-Def}, including recovery from
Bob's full private view on failure.

For obliviousness, replace $G(\sigma)$ in the fresh test execution by
uniform coins, at negligible cost as in Theorem~\ref{thm:ltf}. By PIR
privacy, the queries for $t=0$ and $t=1$ are computationally
indistinguishable. Given $q,w,z$, one can simulate Alice's view
and use the supplied keys to simulate chosen-key trials.
If the Controller's guess $\widehat b$ predicts $b$ with non-negligible
advantage, then $\widehat t=a\oplus\widehat b$ predicts $t$ with the same
advantage, contradicting PIR privacy.
Restoring $G$ gives the desired bound.
\end{proof}

We are using PIR as a form of one-out-of-two OT with partial
information-theoretic protection for the sender. Bob may learn a good deal
about the record he did not request. On failure, however, recovering this
record is equivalent to recovering $w$. As in Theorem~\ref{thm:ltf}, even
an unbounded decoder given Bob's entire private view succeeds with
probability at most $2^{-u(m)}=2^{-\Omega(n)}$. More generally, a saving of
$\omega(\log m)$ bits suffices for negligible recovery probability.
For a general reduction from single-database PIR to OT, see~\cite{DMO00}.
For an LWE-based construction of OT with statistical sender privacy, see~\cite{PVW08}. In general, we can flip information-theoretic protection from the receiver to the sender~\cite{WW06}. 

\emph{Remark.} The PIR scheme of Definition~\ref{PIR-Def} gives an
all-but-one lossy trapdoor function with two branches~\cite{PW08}.
Let $(q,d)=\operatorname{Query}(t;\rho)$ for uniform $\rho$. With public
index $q$ and trapdoor $d$, set
\[
 F_{q,a}(x_0,x_1)=(x_a,y), \qquad y=\operatorname{Ans}(q,x_0,x_1).
\]
If $a\ne t$, $\operatorname{Rec}(d,y)$ gives the missing record.
If $a=t$, it gives $x_a$ itself, so the image has size at most
$2^{L(m)}$ and the loss is at least $2m-L(m)$ bits.
Query privacy hides which branch is lossy.
This observation is related to the construction of collision-resistant
hash functions from PIR by Ishai, Kushilevitz and Ostrovsky~\cite{IKO05} and
that of LTFs from rate-1 OT by D\"ottling et al.~\cite{DGIMM19}.

\section{Relation of CFF to oblivious transfer}
\label{sec:ot}

In CFF, Alice cannot tell whether Bob succeeded, and on failure, the
message remains hard to recover even given Bob's secret key. We use a
hard-core bit of the message to obtain Rabin OT. In weak CFF, Bob may
know $w$ even on failure, so this argument need not apply.

\begin{theorem}\label{thm:ot}
CFF implies oblivious transfer secure against semi-honest parties.
\end{theorem}
\begin{proof}
We construct a Rabin oblivious transfer protocol. 
Alice has a bit $v$ and samples
$W\leftarrow D$ independently of $v$. Bob samples his key as in the CFF
protocol, which the parties execute with a fixed public tape $z$.
Alice then chooses a uniform $u\in\{0,1\}^n$ and sends
$(u,c)$, where $c=v\oplus\langle W,u\rangle$ and the inner product is over $\mathbb F_2$. On success, Bob learns $W$
and recovers $v$ by computing $c\oplus\langle W,u\rangle$; 
on failure, he outputs $\bot$. By balance, each event has
probability $1/2\pm\negl(n)$. Alice cannot distinguish the two events by
obliviousness, since the additional message is computed from her own view
and independent randomness.

Let $V=(\Pi,z,\tau,k)$ denote Bob's view of the CFF
execution. On failure, hiding makes recovery of $W$ from $V$
infeasible. We now show that predicting $\langle W,u\rangle$ on failure is also hard. The Goldreich--Levin hard-core bit theorem~\cite{GL89} implies that
\[
(V,u,\langle W,u\rangle)\mid b=0
\ \approx_c\ (V,u,U_1)\mid b=0,
\]
where $U_1$ is an independent uniform bit. In fact, a predictor of the
inner product with non-negligible advantage would, by list decoding, yield
a polynomial-size list containing $W$ with non-negligible probability;
choosing a random list entry contradicts hiding. This argument
applies to the joint distribution of $(W,V)$ conditioned on failure.
Thus Bob's view on failure hides $v$. 

This is semi-honest Rabin OT, and
Cr\'epeau's reduction~\cite{C87} gives one-out-of-two OT.
\end{proof}

\begin{theorem}\label{thm:separation}
There is an oracle relative to which weak CFF exists for uniform messages,
but oblivious transfer secure against semi-honest parties does not.
\end{theorem}
\begin{proof}
Gertner et al.~\cite{GKMRV00} exhibit an
oracle $\Gamma$ relative to which injective one-way trapdoor functions
exist but even semi-honest OT does not. We construct weak CFF relative
to the same oracle. As in~\cite{GKMRV00}, all parties and adversaries
are uniform polynomial-time machines with access to $\Gamma$.

In their construction, a uniform $\rho\in\{0,1\}^{\lambda}$ determines
the public key $s=f_1(\rho)$ and the trapdoor $d=\rho$. The function
$F_s$ on $2\lambda$-bit inputs is given by
$F_s(m,r)=(f_2(m,r,s),r)$, where $m,r\in\{0,1\}^{\lambda}$.
Given $d$ and $(c,r)=F_s(m,r)$, one recovers $m$ by querying the
decryption component $R(c,d)$ of $\Gamma$. By one-wayness, given
$(s,F_s(x))$ for an independent uniform $x\in\{0,1\}^{2\lambda}$,
any efficient inverter recovers $x$ with probability negligible in $\lambda$.

Let $n=2\lambda+1$. Write $w=(a,x)$, where $a$ is a bit and
$x\in\{0,1\}^{2\lambda}$. We address even message lengths at the end
of the proof. Public setup is deterministic. The protocol ignores $z$
and runs on a fixed public schedule.

\begin{enumerate}
\setlength{\topsep}{2pt}\setlength{\itemsep}{0pt}
\setlength{\parsep}{0pt}\setlength{\partopsep}{0pt}
\item Bob uses the first bit $t$ of his uniform $n$-bit key $k$ as a
selector and the next $\lambda$ bits as $\rho$. He ignores the remaining
bits, generates $(s,d)$ using $\rho$, and sends $s$ to Alice.
\item Alice sends $(a,y)$, where $y=F_s(x)$.
\item Bob inverts $y$ using $d$. He outputs $(a,x)$ if $a\ne t$
and $\bot$ otherwise.
\end{enumerate}

\emph{Balance.} Correctness of inversion gives $b=a\oplus t$ for every
message and key. For each fixed $k,z$, the first bit of a uniform message
is fair, so the success probability is exactly $1/2$.

\emph{Obliviousness.} Condition on the Controller's prior trials and its
choice of $w$ and $z$. 
The fresh bit $t$ is independent of the coins $\rho$
that determine $s$. The entire transcript $\tau=(s,a,y)$ and Alice's
computation are determined by $s$ and the public inputs.
Bob performs the same inversion in either case and uses $t$ only to select his
private output. Hence $t$ remains uniform given the Controller's entire
view, and so does $b=a\oplus t$. Thus $\Pr[C\text{ outputs }b]=1/2$.

\emph{Weak hiding.} We now draw $w=(a,x)$ uniformly at random,
independently of Bob's key. For every fixed $w$ and $\rho$, failure
occurs precisely when $t=a$, which happens with probability $1/2$ over
the choice of $t$. Thus conditioning on failure leaves $a,x,\rho$
independent and uniform. In particular, the transcript on failure has
exactly the distribution $(s,a,F_s(x))$.

Suppose an efficient observer $C^*$ recovers $w$ on failure with
probability $\delta(n)$. We show that this contradicts one-wayness
unless $\delta(n)$ is negligible.

Given $(1^\lambda,s,y)$, where $y=F_s(x)$ for a uniformly random $x$,
set $n=2\lambda+1$, compute $z$ from $1^n$, and run public setup to
obtain $\Pi$. Sample an independent uniform bit $a$. By the preceding
observation, $(\Pi,z,(s,a,y))$ has exactly the distribution of the
observer's view on failure.

Run $C^*$ on this input. If it returns an $n$-bit string, output its
last $2\lambda$ bits. Otherwise, report failure. Whenever $C^*$ recovers
$w$, we recover $x$. Thus we recover $x$ with probability 
$\delta(n)$. By one-wayness, $\delta(n)$ is negligible in $\lambda$
and hence in $n$.

For even $n$, apply the protocol to the first $n-1$ bits of the message
and the first $n-1$ bits of the key. Alice sends the last message bit
in the clear, and Bob appends it to the recovered message on success.
This bit does not affect the success condition and is already known to
the Controller, so balance and obliviousness are unchanged. Even after
conditioning on failure, the last bit is uniform and independent of
the other message bits and Bob's key. The weak hiding argument therefore
applies with $n=2\lambda+2$. We sample one additional uniform bit for
the transcript and take the middle $2\lambda$ bits of any $n$-bit
answer returned by $C^*$.

This proves weak CFF relative to $\Gamma$ exists, whereas
semi-honest OT does not. The protocol fails to achieve CFF because Bob can always
invert $y$, even when he outputs $\bot$.
\end{proof}

The separation rules out a fully black-box construction of OT from weak
CFF, but leaves open a non-black-box one. 
Weak CFF does suffice for key agreement. In each execution Alice
privately samples an independent $W\leftarrow D$. Bob announces $b$ at
the end of the execution. Observation~\ref{hiding-obs} already conditions
on $b=1$, so on success $W$ remains hard to recover from the public
view even after this announcement. The parties can then share the
Goldreich--Levin bit $\langle W,u\rangle$ using a fresh public vector
$u$ chosen by one of the parties. Independent
repetitions yield a shared key.

\section{Beyond uniform messages}
\label{sec:nonuniform}

Where did we use the assumption that the message is uniform? In
Section~\ref{CFF-constructions} we proved obliviousness even for messages
chosen by the Controller. Balance requires only an almost unbiased first
bit. For hiding, what matters is how hard it is to guess the rest of the
message given that bit. 

So we certainly need high min-entropy here. We first ask how much entropy suffices for hiding. Under the DCR assumption we can lower the entropy requirement
considerably. We then return to balance and show how Alice can derive
an almost unbiased bit from language model generation.

\subsection{General entropy bounds}

Write $W=(A,X)\leftarrow D$, where $A$ is the first bit, and let
$k=(t,\sigma)$ be Bob's key. In both constructions Bob fails to get the message precisely
when $A=t$. Thus balance holds whenever $A$ is almost unbiased, that is,
$\Pr[A=0]=1/2\pm\negl(n)$.

Fix Bob's key and the decoder's coins. The decoder can recover at most
one message per transcript. Its probability of recovery on failure is
therefore at most the number of possible transcripts on failure times
the probability of the most likely suffix given $A=t$. We express
the latter in terms of the conditional min-entropy
\[
  H_\infty(X\mid A=t)=-\log_2\max_x\Pr[X=x\mid A=t].
\]
Throughout this section, $\Delta(n)=\omega(\log n)$.

\begin{proposition}\label{prop:nonuniform}
Let $m=n-1$ and let $u(m)$ be the lossiness of the LTF in
Theorem~\ref{thm:ltf}. Suppose $A$ is almost unbiased and, for each
$a\in\{0,1\}$,
\[
  H_\infty(X\mid A=a)\geq m-u(m)+\Delta(n).
\]
Then the protocol of Theorem~\ref{thm:ltf} achieves CFF for $D$.
On failure, even an unbounded decoder given Bob's key recovers $W$
with probability at most $2^{-\Delta(n)}$.
\end{proposition}

\begin{proof}
Balance follows from $b=A\oplus t$ and obliviousness from the proof of Theorem~\ref{thm:ltf}.
Fix Bob's key $k=(t,\sigma)$ and the decoder's coins. Since $W$ is independent of $k$,
conditioning on failure amounts to conditioning on $A=t$. The transcript then depends on
$X$ only through $F_{s_t}(X)$, which takes at most $2^{m-u(m)}$ values. Thus the probability
of recovering $W$ on failure is at most
\[
  2^{m-u(m)}\max_x\Pr[X=x\mid A=t]
  =2^{m-u(m)-H_\infty(X\mid A=t)}\leq 2^{-\Delta(n)}.\qedhere
\]
\end{proof}

For example, let $W=(A,M,R)$, where $M$ is a fixed $d$-bit string
and $A$ and the $(m-d)$-bit string $R$ are independent and uniform.
Since $H_\infty(M,R\mid A=a)=m-d$, we can fix up to $u(m)-\Delta(n)$
bits in this way. Even if $C^*$ knows $M$, recovering $R$ on failure
remains hard. Here $R$ is part of the message Alice receives. If Alice
padded $M$ herself using public coins, $C^*$ would know $R$ as well.

In Theorem~\ref{thm:pir}, with $n=2m+1$ and $X=(X_0,X_1)$, the record
sent in the clear on failure is precisely the one Bob can recover
from his key and the PIR answer. Hence for each key there are at most
$2^{L(m)}$ transcripts on failure. We get the same recovery bound if
$A$ is almost unbiased and
\[
  H_\infty(X_0,X_1\mid A=a)\geq L(m)+\Delta(n)
  \qquad(a\in\{0,1\}).
\]
For $n=2m+2$, sending the last bit $U$ in the clear at most doubles the
number of transcripts. We include $U$ in the min-entropy on the left
and add one on the right.

\subsection{Lowering the entropy requirement under composite residuosity}
\label{sec:lowentropy}

The argument above allows for all $2^{L(m)}$ possible PIR answers
on failure. We can lower the entropy requirement by limiting the set
of possible answers. In the Damg{\aa}rd--Jurik cryptosystem~\cite{DJ01},
there are fewer than $2^\lambda$ encryptions of zero for a $\lambda$-bit
modulus, however long the ciphertexts are. We exploit this by arranging
that, on failure, the requested record always contains zero.

\begin{proposition}\label{prop:lowentropy}
Fix a constant $0<\epsilon<1$ and suppose the DCR assumption holds.
If $A$ is almost unbiased and, for each $a\in\{0,1\}$,
\[
  H_\infty(X\mid A=a)\geq \lceil n^\epsilon\rceil+\Delta(n),
\]
then there is a CFF protocol for $D$. On failure, even an
unbounded decoder given Bob's key recovers $W$ with probability at
most $2^{-\Delta(n)}$.
\end{proposition}
\begin{proof}
Write $w=(a,x)$. Alice puts $x$ in record $a$ and zero in the other
record. Bob requests record $i=1-t$. He thus obtains $x$ if $a\ne t$
and zero if $a=t$.

Assume $\epsilon$ is rational. For sufficiently
large $n$, let $m=n-1$, $\lambda=\lceil n^\epsilon\rceil$ and
$s=\lceil m/(\lambda-1)\rceil$. Every $\lambda$-bit modulus $N$ satisfies
$N^s\geq 2^m$, so we can regard $x$ as an element of $\mathbb Z_{N^s}$.

Bob draws $N=pq$ from the modulus distribution in the DCR assumption.
Here $p$ and $q$ are distinct odd primes of comparable bit length, and $\gcd(N,\varphi(N))=1$. For sufficiently large
$n$, we also have $s<\min\{p,q\}$, as required in~\cite{DJ01}.

Bob uses rejection sampling for $N$ and for a uniform $r\in\mathbb Z_N^*$.
The sampler either returns valid parameters or reports failure after a
polynomial number of trials. We choose the cutoff so that, with uniform
coins, the probability of failure is negligible. This probability bounds
the statistical distance from the original distribution.

As in Theorem~\ref{thm:pir}, a PRG $G$ expands Bob's seed $\sigma$ into
the random tape for the bounded sampler. If sampling succeeds, Bob
keeps the decryption key and sends Alice $N$ and an encryption of $i$,
\[
  c=(1+N)^i r^{N^s}\bmod N^{s+1}.
\]
Alice sets $x_a=x$ and $x_{1-a}=0$. Working modulo $N^{s+1}$, she computes
\[
  y=(1+N)^{x_0}c^{x_1-x_0}
   = (1+N)^{x_i}\bigl(r^{x_1-x_0}\bigr)^{N^s},
\]
since $x_0+i(x_1-x_0)=x_i$. She sends $(a,y)$ to Bob.

If the sampler reports failure, Bob sends $i$ in the clear, and Alice
replies with $(a,x_i)$, padding $x_i$ as in Section~\ref{sec:pir}.
In either case, Bob outputs $\bot$ if $a=t$. Otherwise, he recovers
$x$ by decryption or directly from Alice's reply and outputs $(a,x)$.

Thus $b=a\oplus t$ for every key, which gives balance. For obliviousness,
replace $G(\sigma)$ by uniform coins as in Theorem~\ref{thm:pir}.
Bob then sends $i$ in the clear with negligible probability. Otherwise,
the DCR assumption ensures that the encryption hides $i$. The argument
applies because both $n$ and $s$ are polynomially bounded in $\lambda$.

For hiding, fix Bob's key and hence his query. On failure, $a=t$
and $x_i=0$. For an encrypted query, $y$ belongs to the subgroup of
encryptions of zero, which has order $|\mathbb Z_N^*|<2^\lambda$.
For a request in the clear, Alice's reply is fixed. In either case
there are fewer than $2^\lambda$ possible transcripts on failure.
As in Proposition~\ref{prop:nonuniform}, the probability
of recovering $W$ on failure is at most
\[
  2^\lambda\max_x\Pr[X=x\mid A=t]\leq 2^{-\Delta(n)}.\qedhere
\]
\end{proof}

Proposition~\ref{prop:nonuniform} also applies to the LTFs
of~\cite{RS08,FGKRS10}, whose lossy images have size at most $2^\lambda$.
The map $x\mapsto y$ above is itself a restriction of an all-but-one LTF.

How much entropy is necessary? Even without the assumption that $D$ has
negligible collision probability, weak CFF requires
$H_\infty(W)=\omega(\log n)$. Indeed, $C^*$ can ignore the
transcript, draw an independent $W'\leftarrow D$ and guess $W'$.
By Observation~\ref{hiding-obs},
$2^{-2H_\infty(W)}\leq\Pr[W'=W]\leq\negl(n)$.

Can we achieve CFF, for example, when $A$ is almost unbiased and $X$
has $(\log n)^2$ bits of min-entropy given either value of $A$?
Simply taking $\lambda$ of order $(\log n)^2$ in the construction above
does not settle this question. A Controller running in polynomial time
in $n$ could then take superpolynomial time in $\lambda$, beyond the
guarantee of the DCR assumption.

\subsection{Obtaining an almost unbiased bit from autoregressive text}

In the above description
Bob succeeds in decrypting the message exactly when the first bit of the message differs from his private
bit. For balance, the first bit must therefore be almost unbiased. Yet a language
model may always start its answer to a given prompt with the same token, even
when the answer as a whole has high min-entropy. 

To handle we need to devise a {\em seedless bit extractor} that works for the given source. The idea is to partition the possible texts into two sets of nearly equal
probability. Alice prepends a bit indicating which set contains her text.
For any given text this bit is deterministic and publicly computable.
Over a random text sampled from the distribution, however, it is almost unbiased. 

How can we find such a partition? Order the possible texts lexicographically
and accumulate their probabilities until the sum first reaches or exceeds $1/2$.
Assign bit $0$ to the texts counted so far (up to half) and bit $1$ to the rest.
The excess of the value $0$ over $1/2$ is at most the probability of the last text added,
which is negligible by the min-entropy assumption.

To do it efficiently,
Alice need not enumerate the texts. She need only estimate the probability
that an independent answer to the same prompt would precede hers.
For an autoregressive source (such as an LLM), she can do so one prefix at a time.

Fix a public context $c$ consisting of the prompt, text length and decoding
rule. The context is part of the source specification and remains fixed
as the public inputs $z$ in Definition~\ref{CFF-Def} vary.
Let $T=(T_1,\ldots,T_L)$ be a sequence of $L$ tokens from an ordered
vocabulary $V$, efficiently sampled given $c$ and independently of Bob's
key and the public coins. Write $x(t)$ for the concatenation of the
fixed-width encoding of the tokens of $t$. Its length is
$m=L\lceil\log_2|V|\rceil$. Set $n=m+1$.

Assume that, given a prefix, we can compute next-token probabilities
to within $2^{-2n}$ in deterministic polynomial time. For superpolynomial
$|V|$, we require the same for cumulative probabilities.

\begin{proposition}\label{prop:text}
Let $B(n)=m-u(m)$ for an LTF with lossiness $u(m)$, or let
$B(n)=\lceil n^\epsilon\rceil$ under the DCR assumption for any fixed
$0<\epsilon<1$. If
\[
  H_\infty(T\mid c)\geq B(n)+\Delta(n)+2,
\]
then there is a CFF protocol for an efficiently computable injective
$n$-bit encoding of $T$.
\end{proposition}
\begin{proof}
Grouping texts by the first position at which they differ from $t$ gives
\[
  Q_c(t)=\Pr[T<t\mid c]
  =\sum_{j=1}^L \Pr[T_{<j}=t_{<j}\mid c]
    \sum_{v<t_j}\Pr[T_j=v\mid c,T_{<j}=t_{<j}].
\]
Each summand is a product of $j-1$ next-token probabilities and one
cumulative probability. For poly-size $V$, Alice computes the
latter by summation. Clipping all estimates to $[0,1]$ cannot increase
their errors, and the error in each product is at most the sum of the
errors in its factors. Thus Alice can compute $\widetilde Q_c(t)$ in
polynomial time with error at most $\operatorname{poly}(n)2^{-2n}\leq
2^{-n}$ for large $n$.

Set $A_c(t)=0$ if $\widetilde Q_c(t)<1/2$ and $1$ otherwise.
Let $p=\max_t\Pr[T=t\mid c]$. For any $0<q<1$, the texts with
$Q_c(t)<q$ form the shortest initial segment of total probability
at least $q$. Its last text contributes at most $p$, so
$q\leq\Pr[Q_c(T)<q\mid c]\leq q+p$. Since
\[
  \{Q_c(T)<1/2-2^{-n}\}\subseteq\{A_c(T)=0\}
  \subseteq\{Q_c(T)<1/2+2^{-n}\},
\]
applying these bounds at $q=1/2\pm 2^{-n}$ gives
\[
  \frac12-2^{-n}\leq\Pr[A_c(T)=0\mid c]\leq\frac12+2^{-n}+p.
\]
Since $p=2^{-H_\infty(T\mid c)}$ is negligible, $A_c(T)$ is almost
unbiased.

Let $W=(A_c(T),x(T))$. For large $n$, each value of $A_c(T)$ has
probability at least $1/4$, so conditioning on it can increase the
probability of any text by at most a factor of four. Since $x$ is
injective, for each $a\in\{0,1\}$,
\[
  H_\infty(x(T)\mid A_c(T)=a,c)
  \geq H_\infty(T\mid c)-2\geq B(n)+\Delta(n).
\]
Proposition~\ref{prop:nonuniform} or~\ref{prop:lowentropy} now applies
to the distribution of $W$. Given $c$, one can efficiently recover
$T$ from $W$ and conversely. Thus the probability of recovering $T$
on failure is also at most $2^{-\Delta(n)}$, even given Bob's key.
\end{proof}

In~\cite{VZ26}, Alice uses private coins to hide a message in a conversation.
Here the text itself is the message. Alice and the Controller can both
compute the extra bit. Only Bob knows whether it differs from his private
bit and hence whether he succeeded.

\paragraph{Acknowledgments} We thank Jeff Champion for pointing out anamorphic encryption.

\paragraph{AI Methodology:} The scenario definitions, constructions and theorems are due to the authors. GPT-6.3 Astra was used in writing the work. 

\bibliographystyle{plain}
\bibliography{references}

\end{document}